\documentclass[%
 reprint,
 amsmath,amssymb,
 aps,
pra,
]{revtex4-2}

\usepackage{graphicx}
\usepackage{dcolumn}
\usepackage{bm}
\usepackage{siunitx}

\begin{document}

\preprint{APS/123-QED}

\title{\textcolor{black}{Anisotropic wetting on uniaxial wrinkled surfaces: \\drop deformation scaling with roughness and intrinsic fluid wettability}}
\author{Hisay Lama$^{a}$, Luis M. G. Torquato$^{a}$ and Jo\~ao T. Cabral$^{a}$}
\email{E-mail:j.cabral@imperial.ac.uk}

\affiliation{Department of Chemical Engineering, Imperial College London, London SW7 2AZ, United Kingdom}

\footnotetext{\textit{$^{a}$Department of Chemical Engineering, Imperial College London, London SW7 2AZ, United Kingdom; $^{\ast}$E-mail:j.cabral@imperial.ac.uk}}


%
\begin{abstract}
\textcolor{black}{We investigate the combined roles of surface topography and fluid wettability on droplet footprint anisotropy and sliding propensity. Employing uniaxial (1D) wrinkling patterns yielding Wenzel roughness $r \simeq$ 1-1.19, we map the behaviour of a wide range of simple fluids and surfactant solutions, spanning surface tension $\gamma\approx$ 22-73 mN/m and intrinsic contact angle $\theta_Y \approx 10-120 ^\circ$, in over 100 independent experiments. Introducing an excess free energy, $\Pi \equiv \gamma (1-\cos \theta_Y)$, describing the resistance to droplet spreading, we obtain a simple scaling between droplet shape anisotropy and roughness, such that  $\alpha_R \Pi = r\Pi + \delta$. As expected, deviation $\delta$ increase with $r$ and decreasing $\gamma$ and/or $\theta_Y$, yet remain modest, up to $\sim$ 10\% for moderate surface roughness and low surface tension (or contact angle). Increasing droplet anisotropy $\alpha_R$, in turn, increases the propensity for droplet sliding. Our framework provides thus a simple approach to estimating droplet footprint and sliding behaviour on unidirectional-patterned surfaces, relevant to a plethora of practical contexts.}
\end{abstract}

\maketitle


\section{\label{sec:level1}Introduction}

Droplets placed on surfaces with directional  topographies, e.g., stripes, grooves, wrinkles,~\cite{morita2005macroscopic, kusumaatmaja2006drop, chung2007anisotropic, khare2009tunable, park2012nanotextured, smith2021droplets, park2021anisotropic, ma2024experiment, lama2025iso} or chemical heterogeneities~\cite{bliznyuk2009scaling} often exhibit anisotropic wetting,  leading to asymmetric base radii and contact line curvature~\cite{chung2007anisotropic, park2021anisotropic, ma2024experiment, lama2025iso}. Such wetting anisotropy modulates liquid coverage, pinning and transport, providing an effective route to controlling droplet mobility,~\cite{mahadevan1999rolling,kim2002sliding,varagnolo2013stick, sbragaglia2014sliding,yilbas2017dynamics, damle2017nano,smith2018rolling,yariv2019speed,sadullah2020bidirectional,xue2025droplets, chao2025nonmonotonic} commonly observed in nature. Anisotropic wetting in plants is well-documented, for instance in the carnivorous pitcher plant \textit{Nepenthes}, to facilitate the directional transport of liquid, nectar, and prey into the trap,~\cite{bohn2004insect,li2020liquid,labonte2021disentangling,lessware2025carnivorous} or on the leaves of crops such as \textit{Oryza sativa}~\cite{zhou2017evaporation, ji2021leaf} and \textit{Zea mays}~\cite{zhu2022drop}, influencing the adhesion, surface coverage and the retention of agrochemical sprays. Understanding anisotropic wetting on structured surfaces is thus useful for applications ranging from self-cleaning functional coatings, to the development of novel formulations for agrochemical sprays~\cite{park2012nanotextured,yao2014spray,gart2015droplet, li2020liquid,wang2021enhancing,wang2023wetting, shi2022effective, chen2024bioinspired, wang2024bioinspired, boylan2024patterned, kusumaatmaja2006drop, lu2024droplet,perumanath2023contaminant, schmid2023imparting,lama2020modulation, mondal2023physics}. \par 
Surface wettability is characterised by the physicochemical affinity between a liquid and the solid substrate, quantified through the apparent contact angle ($\theta$) and `footprint' (or contact line) of a static droplet.~\cite{de1985wetting} These quantities encode the interplay between the interfacial free energies, corresponding to solid-liquid ($\gamma_{sl}$), liquid-air ($\gamma_{la}$) and solid-air ($\gamma_{sa}$) interfaces~\cite{de1985wetting,bico2001rough,quere2008wetting,bonn2009wetting}, collectively governed by surface chemistry and surface heterogeneity. Physical or chemical heterogeneities, for instance, introduced by a surface pattern, can yield isotropic or directional (anisotropic) surface roughness ($r$), whose impact on droplet shape remains a field of current interest~\cite{wang2007spreading, bliznyuk2009scaling,  laan2014maximum,afferrante2015statistical, park2021anisotropic, sanjay2025unifying,lee2025droplets,wu2025unveiling}.
However, a systematic understanding of how footprint morphology correlates with the surface tension $\gamma_{la}$ of diverse fluids, encompassing both simple and complex fluids, across different roughness $r$, remains unexplored. \par
Here, we examine the coupled effects of liquid surface tension and surface roughness on wetting anisotropy, characterise the role of capillarity in governing the droplet footprint morphology, and investigate droplet mobility on vertically inclined surfaces. Using uniaxial (1D) microwrinkled surfaces fabricated on polydimethylsiloxane (PDMS), we study the wetting anisotropy of fluids with widely varying surface tension. We then map the transition from isotropic to anisotropic wetting as a function of surface roughness and intrinsic wettability, which collectively govern the spreadability of the liquid.  \textcolor{black}{We establish an approximate scaling relation linking droplet footprint anisotropy to surface roughness $r$ and intrinsic wettability, which holds for all fluid types investigated, with modest deviations at high roughness and low surface tension.} \textcolor{black}{The impact of droplet anisotropy on mobility is then illustrated through spontaneous sliding experiments, unveiling that increasing the wrinkling amplitude enhances the droplet sliding speed. These results provide a unified framework connecting surface free energy, wetting anisotropy, and droplet mobility, with implications for passive liquid transport and the design of self-cleaning interfaces.}
\begin{figure*}[htb]
    \centering
    \includegraphics[width=\linewidth]{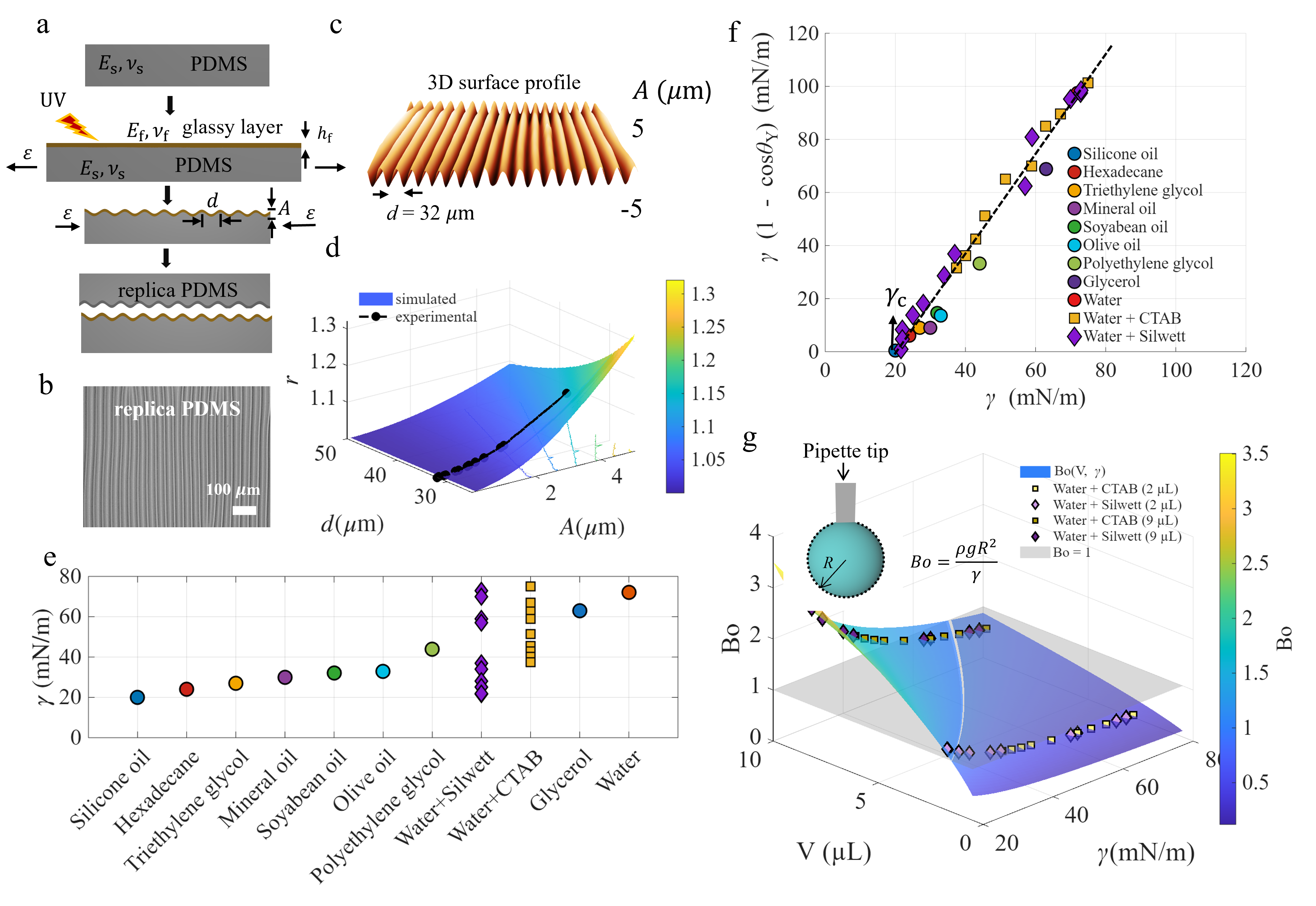}
    \caption{Fabrication of one-dimensional (1D) wrinkled surfaces and characterisation of their topography and wettability with various liquids. (a) Schematic of the fabrication of one-dimensional (1D) wrinkled PDMS surfaces via UV–ozone (UVO) exposure of prestrained pristine PDMS for 2\,h. Subsequent application of compressive strain ($\varepsilon \approx 36\%$) generates periodic wrinkles, which are replicated onto fresh PDMS, producing patterns with wavelength $d$ and amplitude $A$. (b) Brightfield optical microscopy image of the resulting wrinkled PDMS surface. (c) Representative profilometry scan showing the three-dimensional surface profile of the wrinkled PDMS; the color bar indicates wrinkle amplitudes ranging from $-5$ to $5\,\mu$m and the wrinkling periodicity, $d \approx 32 \mu$m. (d) Three-dimensional mesh plot of the Wenzel roughness factor $r$ as a function of wrinkle periodicity $d$ and amplitude $A$ for a 1D sinusoidal wrinkle; scattered dots represents the experimental data. (e) Surface tension, $\gamma$, of model simple fluids and two concentration series of aqueous surfactant solutions of Silwet-L77 and CTAB measured at room temperature ($\sim 22^\circ$C) (f) Intrinsic contact angle, $\theta_Y$, measured on PDMS as a function of surface tension, $\gamma$, for all simple and complex fluids investigated. The data are expressed in terms of $\gamma(1-\cos\theta_Y)$, and plotted against $\gamma$, indicating the capillary energy scale used in the analysis. (g) Bond number, $Bo=\rho g R^2/\gamma$, plotted as a function of droplet volume $V$ and surface tension $\gamma$, highlighting the experimental regime explored in this study.}
    \label{fig:fig_1}
\end{figure*}
\section{\label{sec:level2}Methods}
\subsection{Fabrication and characterisation of 1D microwrinkles}
Model rough surfaces were fabricated by 1D surface wrinkling. Polydimethylsiloxane (PDMS) elastomers were prepared using Sylgard 184 (Dow Corning, USA), mixing the base and crosslinker in a 10:1 weight ratio,  
stirred with a spatula for 5 min,  
degassed in a vaccum desiccator to remove air bubbles cast into a Petri dish and cured at 75$^\circ$C for 1 h, yielding PDMS slabs of 1.4\,mm thickness. Rectangular specimens (60\,mm × 30\,mm, length and width) were then cut and mounted onto a custom-built uniaxial strain stage. 
Pre-stretched PDMS was exposed to UV ozonolysis (UVO, Novoscan, PSD Pro Series, USA), with a surface-to-lamp distance of 8\,mm for 60 - 120 min. This treatment produces a glassy skin layer atop a PDMS elastomer substrate, with varying skin thickness, as extensively documented in the literature ~\cite{ouyang2000uv,Efimenko2002, olah2005hydrophobic, Chiche2008, cai2012creasing, zang2012localized}. Upon strain release, the bilayer is subjected to a compressive strain ($\varepsilon$) ranging from 5 to 36\%, inducing a 1D linear microwrinkles characterised by a wrinkling periodicity $d$ and amplitude $A$. The oxidized, wrinkled PDMS surfaces were then replicated onto fresh PDMS \cite{Chiche2008,qin2010soft}, by a silane treatment with octadecyltrichlorosilane (ODTS) vapour \cite{lama2025iso}, resulting in a self-assembled monolayer of ODTS that reduces interfacial adhesion, and curing of a PDMS replica which is finally peeled off, as described in Fig.~\ref{fig:fig_1}(a). The surface morphology of the replicated surface, in terms of wrinkling $A$ and $d$, 
is obtained by profilometery (Bruker DektakXT) analysed using Gwyddion. The 3D surface profile and the microscopy image of a representative surface are depicted in Fig.~\ref{fig:fig_1}(b) and (c), respectively. 
The 1D wrinkled surface has a sinusoidal surface topography, with a Wenzel roughness \textcolor{black}{(the ratio of actual surface area to projected area) estimated in this case as}~\cite{johnson1993wetting, chung2007anisotropic}: 
\begin{equation}
    r = \frac{4\pi A}{d R ^2} \int_0 ^ {R_c} \{ \frac{d^2 x^2}{4\pi^2 A^2} + x^2 \sin^2 \frac{2 \pi x}{d} \}^{1/2} dx
    \label{eq1}
\end{equation}
where integration is evaluated across a reference droplet radius $R$. In Fig.~\ref{fig:fig_1}(d), the 3D plot depicts the roughness $r$ for different combinations of amplitude, $A$ and periodicity, $d$, resulting in the magnitude of $r$ varying from 1 to 1.35, with $r = 1$ corresponding to a planar surface ($A = 0$) and $r > 1$ a rough surface ($A>0$). \textcolor{black}{For our study we select $d$ = 28 -- 40 $\mu$m and vary $0\leq A \lesssim 6\mu$m (i.e., corresponding to up to 12 $\mu$m valley to peak height), yielding surface roughness $r$ from 1 to 1.19 (evaluated using Eq.~\ref{eq1}).} 

\subsection{Reference liquids and surfactant solutions with wide varying wettability}
A range of liquids, with surface tension spanning from $\gamma = 22$ mN/m  to 72 mN/m as shown in Fig.~\ref{fig:fig_1}(e), was selected for our study, broadly classified as simple fluids and surfactant solutions. In short, the simple fluids include (i) silicone oil, (ii) hexadecane, (iii) triethylene glycol divinyl ether, (iv) mineral oil, (v) soyabean oil, (vi) olive oil, (vii) polyethylene glycol, (viii) glycerol and (ix) water. Two series of aqueous surfactant solutions were prepared from (a) cetyltrimethylammonium bromide (CTAB), a common cationic surfactant, and (b) Silwet L-77, a commercial non-ionic organosilicone surfactant, known for its `super-spreading' behaviour. We recorded the dynamic surface tension of surfactant solutions, and record the value of $\gamma$ at 100 s, providing a robust estimate for their steady state value (Fig. S1). The supplier, physical properties and characterisation of these systems (literature data and pendant drop tensiometry) are provided in Supplementary Information. 
\subsection{Intrinsic wettability relation to surface tension}
The intrinsic wettability of PDMS surfaces with respect to all reference liquids 
was measured by the static contact angle, $\theta_Y$, for a $2\mu$L liquid drop using a sessile configuration on a planar surface  with a drop shape analyser (DSA25S, Krüss, Germany). The resulting wettability parameter, $\gamma(1 - \cos \theta_Y)$, yielding the capillarity energy required to spread a droplet per unit area, is plotted as a function of surface tension, $\gamma$, in Fig.~\ref{fig:fig_1}(f). Despite the chemical diversity of samples, the data collapse onto a linear relationship with an intercept at $\gamma \simeq 20$ mN/m, where  $1 - \cos \theta_Y = 0$, in a so-called Zisman plot~\cite{zisman1964relation}. The intercept  represents the critical surface tension, $\gamma_c$, below which the liquid spreads as a film on the PDMS surface, instead of forming a stable sessile droplet. To characterise the combinations of fluid and surface properties, we construct a calibration curve of surface tension, $\gamma$, versus intrinsic contact angle, $\theta_Y$ obtained by fitting the data to a second-order polynomial (see Fig.\,S3).
\begin{figure*}[ht]
    \centering
    \includegraphics[width=\linewidth]{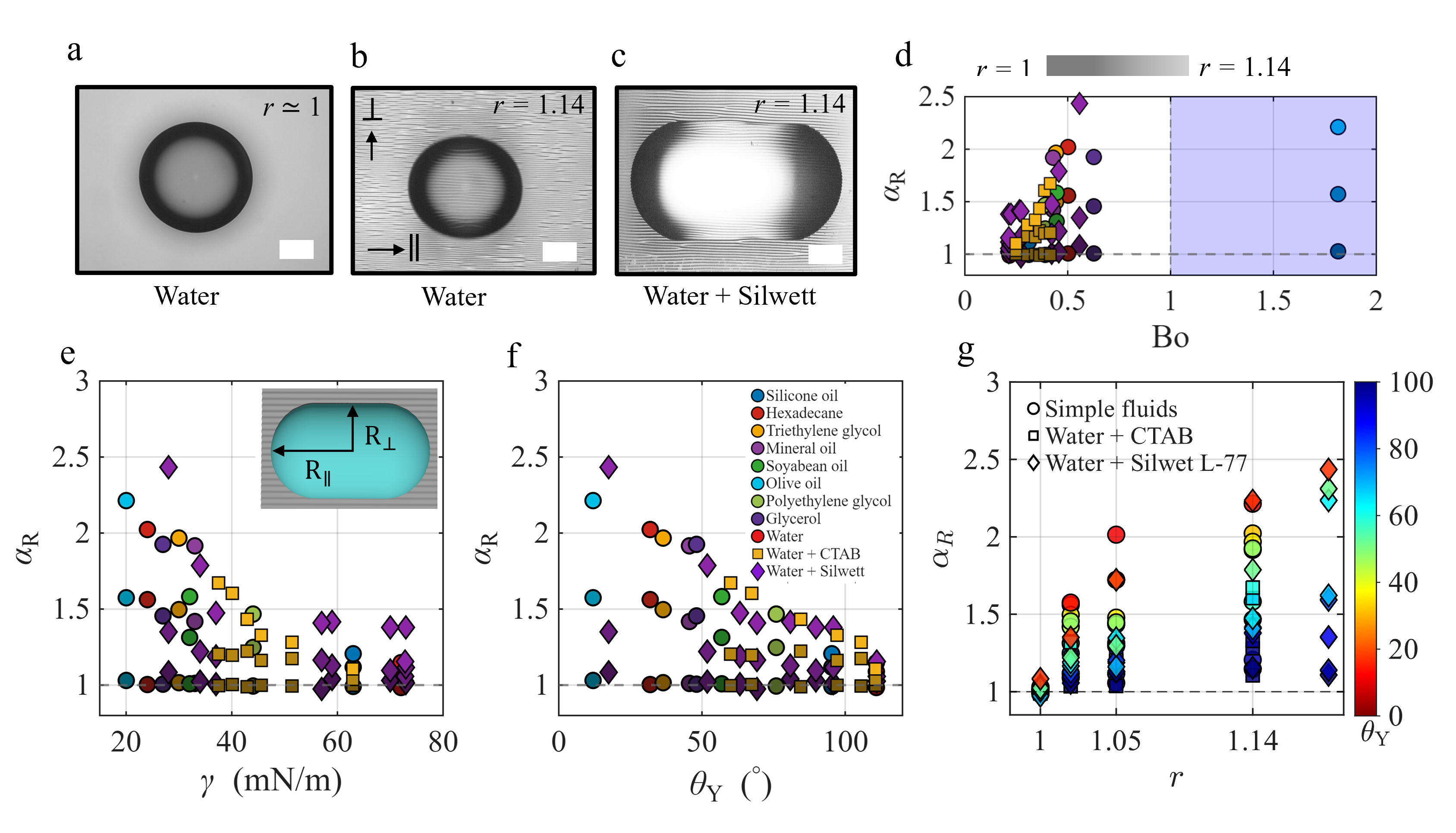}
    \caption{Droplet footprint anisotropy with surface wettability and Wenzel roughness for various liquids. Bright-field optical microscopy images of (a,b) a $2\mu$L water droplet ($\gamma \simeq 72$mN/m) on PDMS surfaces $r \simeq 1$ and 1.14, and (c) with an aqueous solution of Silwet-L77 ($\gamma \simeq 35 $mN/m) on $r \simeq 1.14$. The scale bar corresponding to 500 $\mu$m, and the parallel ($\parallel$) and perpendicular ($\perp$) directions relative to the wrinkling pattern are indicated. \textcolor{black}{Droplet footprint anisotropy, $\alpha_R \equiv R_\parallel / R_\perp$, for all simple fluids and surfactant solutions, plotted as a function of (d) Bond number $Bo$, (e) surface tension $\gamma$, (f) intrinsic contact angle $\theta_Y$, and (g) roughness $r$. The symbols correspond to specific fluids, and varying dark to bright colour to increasing $r$ (representative $r$=0, 1.05 and 1.14 shown for clarity). In panel (g) the fluids are labelled collectively as `simple fluids', and water+CTAB and water+Silwet L77, with corresponding $\theta_Y$ indicated on the colour bar; and five distinct $r$ (1, 1.02, 1.05, 1.14 and 1.19) are examined.} All $\alpha_R$ values represent the mean of three independent measurements, with estimated uncertainty of $\pm 0.1$.}
    \label{fig:fig_2}
\end{figure*}
%
\subsection{Effective fluid wettability on 1D surface wrinkles}
To investigate roughness-driven wettability, the wetting properties of all fluids (of varying $\gamma$) was measured on wrinkled PDMS surfaces of varying roughness, $r$. Surfaces with finite roughness ($r>1$) are characterised by an `effective' wettability, given by either the apparent contact angle, $\theta$ (which differs from the intrinsic Young contact angle $\theta_Y$), or equivalently by the deformation in the shape of the droplet footprint geometry. For various combinations of the volume, $V$ and surface tension $\gamma$, the Bond number ($Bo\equiv\rho g R^2/\gamma$, where $\rho$ is density and $R$ is the suspended droplet radius) landscape is depicted in Fig.~\ref{fig:fig_1}(g), with the overlayed data corresponding to the $V$ = 2 and 9$\mu$L. 
To ensure that the wettability of a sessile drop is governed by capillarity rather than gravity, we select $V$ = 2$\mu$L, for all our wetting experiments with different test liquids, yielding Bond numbers in the range $Bo$ = 0.3 to 1.1.
\begin{figure}
    \centering
    \includegraphics[width=\linewidth]{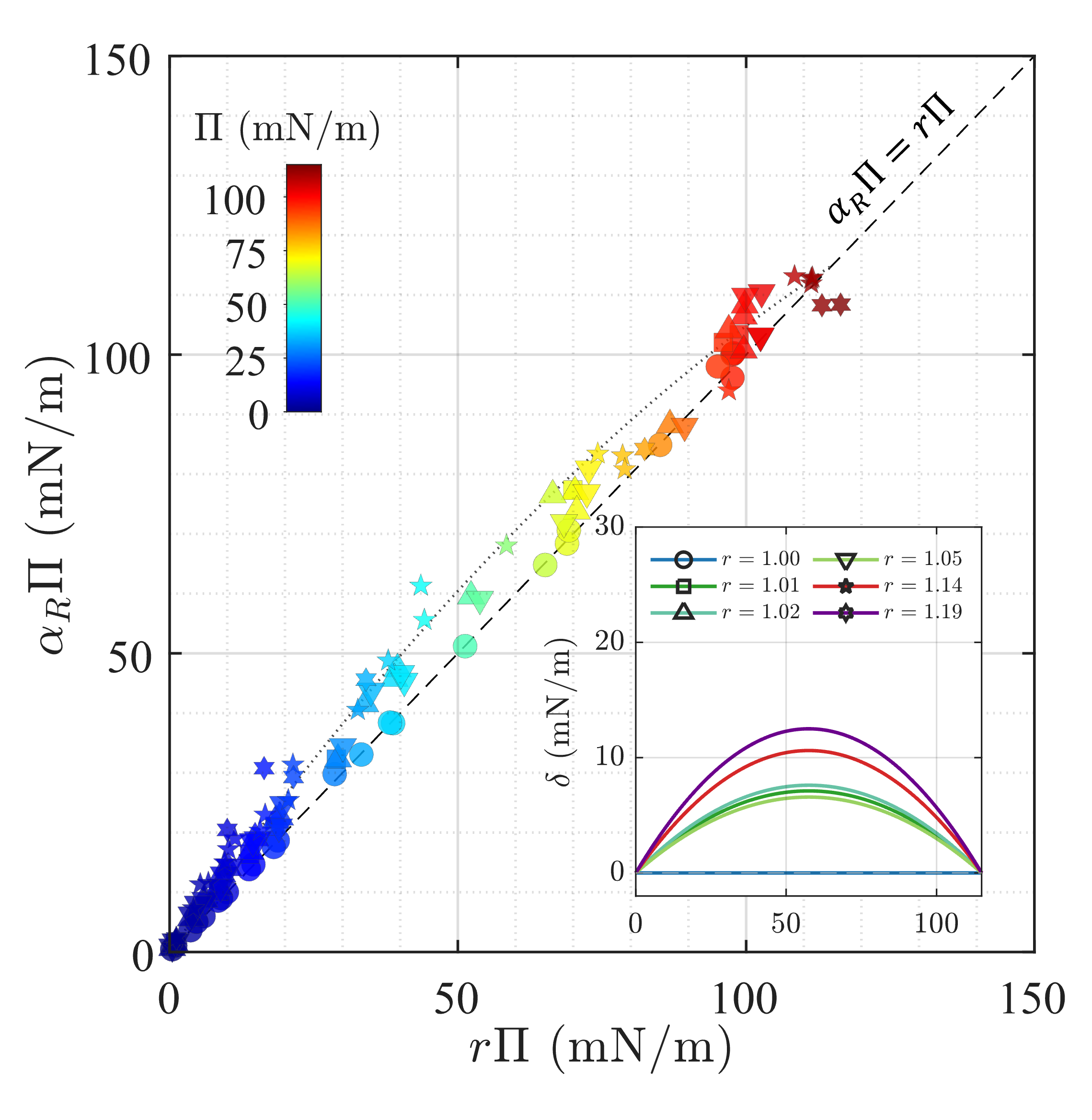}
    \caption{\textcolor{black}{Relation between droplet shape anisotropy and roughness expressed as  
    $\alpha_R \Pi = r\Pi + \delta$, where the dashed line corresponds to the linear scaling ($\alpha_R \Pi = r\Pi$). Inset shows deviations $\delta$, obtained by an approximate parabollic fit, for various $r$ values. The data points are coloured according to $\Pi$ and symbols correspond to roughness $r$. The data collapse onto the linear scaling at both extremes of $r\Pi$ with modest deviations observed for increasing $r$, and for lower $\gamma$ or $\theta_Y$ values. Deviations to the linear relation are illustrated by the dotted curve corresponding to $r$=1.14. } 
    } 
    \label{fig:2_1}
\end{figure}
Because the x-axis is $r\Pi$, the isotropic baseline $\alpha_R\Pi=\Pi$ appears as a family of lines $y=x/r$
rather than a single line; at fixed $r\Pi$, larger roughness corresponds to smaller $\Pi$, so the baseline shifts downward with increasing $r$.

All footprint measurements were performed within 100\,s to minimise evaporation effects (see Fig.\,S4). Liquid droplets on planar surfaces ($r=1$) exhibit a circular footprint, and this circular symmetry is progressively broken as $r$ increases beyond unity and the droplet footprint deforms. We quantify droplet wettability on uniaxial (1D) wrinkled surface in terms of shape anisotropy, $\alpha_R = R_\parallel/R_\perp$, which is the ratio of the footprint radii along two orthogonal directions relative to the wrinkle orientation: parallel $R_\parallel$ and perpendicular $R_\perp$ to the wrinkles. We image the footprint of a sessile droplet using bright-field optical microscopy, with an Olympus BX41M microscope, $5\times$ objective (NA = 0.10), equipped with a Basler acA2000-165uc camera (Germany)
The droplet radii were extracted using  thresholding and binarisation routines implemented in MATLAB. Representative microscopy images of droplet footprints exhibiting different $\alpha_R$ for varying $\theta_Y$ on a surface of $r>1$ are shown in S.I Fig.\,S5. Determining the static contact angle for low-surface-tension liquids ($<22$mN/m) was challenging due to their tendency to form thin liquid films. This behaviour can affect the determination of the static droplet footprint radii, $R_\perp$ and $R_\parallel$. Therefore, we evaluate $\alpha_R$ at the point where $R_\perp$ reaches steady state (see Fig.\,S5 - Fig.\,S8). 
\subsection{Droplet sliding on 1D surface wrinkles}
Droplet sliding experiments on wrinkled surfaces were conducted for different intrinsic wettabilities. In all experiments, droplets of varying volume were deposited gently onto the wrinkled surfaces using a micropipette. The sliding droplet motion was recorded with a camera (Basler acA2000-165uc) equipped with a fixed focal length lens (6 mm/F 1.4) from Edmund optics USA at 0.05 s intervals.




%
\section{\label{sec:level3}Results and Discussion}

\subsection{Surface wrinkled induced droplet footprint anisotropy}
We first examine how the surface wettability and the droplet footprint geometry vary with roughness, $r$ and  the Young's contact angle, $\theta_Y$, for all fluids of varying $\gamma$, and  Bond number $Bo \in [0.3, \, 1.8]$. To quantify the roughness-induced variation, we analyse the change in wettability in terms of a droplet shape anisotropy, $\alpha_R$, characterising the deformation of a droplet footprint using a fixed $ V=2\mu$L volume. Increasing roughness from $r = 1$ to $r = 1.14$ of a 1D wrinkled surface led to transitions from circular to elongated shapes, provided the surface tension $\gamma$ is lower than that of water. Figure~\ref{fig:fig_2}(a) and (b) show micrographs of a water droplet exhibiting an effectively circular footprint at both $r \simeq 1$ (flat surface) and $r \simeq 1.14$ (1D wrinkled surface). By contrast, water+Silwet L77 (0.5 v/v\%, $\gamma \simeq 35$ mN/m) droplets exhibit a significantly elongated capsule shape on the same $r \simeq 1.14$ surface  (Fig.~\ref{fig:fig_2}(c)).  Fig.~\ref{fig:fig_2}(d), (e) and (f), establish the variation of droplet shape anisotropy, $\alpha_R$, with $Bo$, $\gamma$ and $\theta_Y$, respectively, for $r = 1, 1.05$ and $1.14$. 
As expected, $\alpha_R$ increases with increasing $Bo$ number (equivalent to decreasing $\gamma$ at fixed volume, related to the gravity term), as shown in  Fig.~\ref{fig:fig_2}(d). Increasing
$Bo$ number reduces the capillary length, $l_c$, thereby enhancing the gravitational flattening and promoting the amplified spreading and corresponding $\alpha_R$. The scaling $l_c \propto 1/\sqrt{Bo}$ rationalises the enhanced spreading of the droplets. Furthermore, as apparent in Fig.~\ref{fig:fig_2}(d), for a same $Bo$ number, the magnitude of $\alpha_r$ is amplified with increasing $r$ (from 1 to 1.14). This upward shift indicates that $r$ in 1D wrinkled surfaces enhances directional spreading, thus elongating the droplet footprint. Figure~\ref{fig:fig_2}(e) and (f) quantify the systematic decrease in $\alpha_R$ with increasing $\gamma$, and $\theta_Y$ respectively. This progressive reduction in $\alpha_R$ indicates a transition towards the circular shape of the footprint as wettability decreases (thus increasing $\gamma$ or $\theta_Y$). \textcolor{black}{As evident from Fig.~\ref{fig:fig_2}(g), at $r=1$,  $\alpha_R\approx1$, regardless of $\theta_Y$, whereas for $r>1$, $\alpha_R$ depends on both $r$ and $\theta_Y$.}
\par

\begin{figure*}[ht]
    \centering    
    \includegraphics[width=0.9\linewidth]{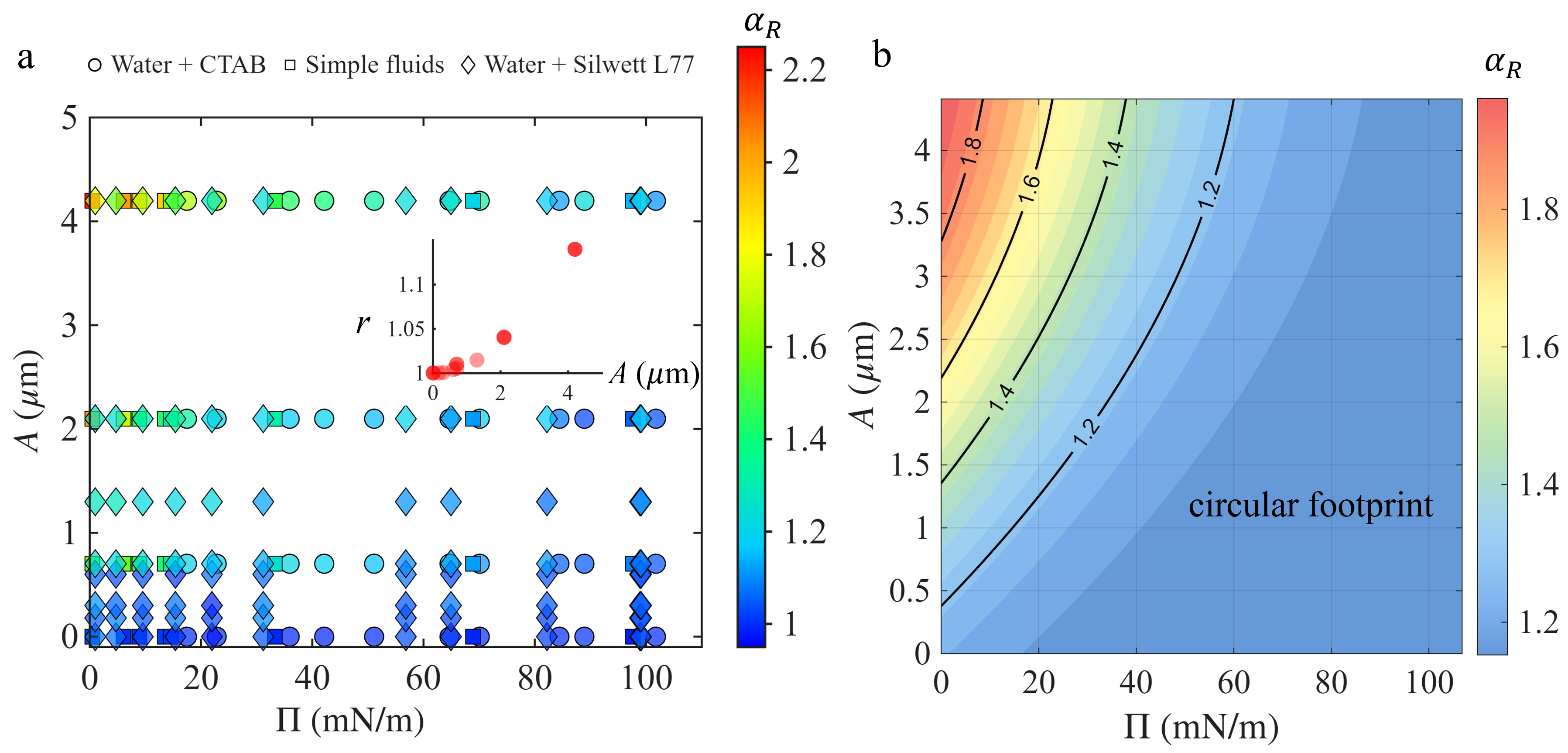}
    \caption{Parameter space illustrating droplet footprint anisotropy $\alpha_R$ as a function of wrinkling amplitude $A$, and capillary energy $\Pi$ for a fixed wrinkle periodicity ($d \approx 32\mu$m). (a) Scatter plot of $\alpha_R$ in the $\Pi$–$A$ space, with the colour scale representing $\alpha_R$ in the range $1$–$2.2$. The surface topography is parameterised by the wrinkling amplitude $A$. The inset shows the variation of the Wenzel roughness $r$ with $A$. The symbol on top of the plot corresponds to the respective fluids, viz., water+CTAB, simple fluids, and water+Silwet-L77. (b) Smoothed parameter space with iso-lines of constant $\alpha_R$ obtained from fitting the scattered data. The iso-lines delineate different wetting regimes: $\alpha_R \lesssim 1.2$ corresponds to near-circular droplets, and $\alpha_R > 1.2$ indicates increasing ellipticity, progressively yielding elongated droplet footprints.} 
    \label{fig:fig_3}
\end{figure*}

\textcolor{black}{To describe the coupled influence of $r$, $\gamma$ and $\theta_Y$ on the deformation $\alpha_R$ of a sessile droplet on a 1D microwrinkled surface, we introduce $\Pi \equiv \gamma (1 - \cos \theta_Y)$, representing the excess free energy per unit area required to advance the droplet footprint on a planar surface. 
In the limit $\Pi\rightarrow 0$ (i.e., $\gamma$ and/or $\theta_Y \rightarrow 0$), there is complete wetting, whereas increasing $\gamma$ and/or $\theta_Y$ leads to larger $\Pi$, indicating finite energetic resistance to  spreading. We then define the scaled quantity $r\Pi$, yielding an effective capillary energy per unit area required to advance the droplet on a rough surface with roughness $r$. This quantity accounts for the increased solid-liquid interfacial area and the amplified energy cost. We further introduce the product $\alpha_R \Pi$, which is the capillary energy per unit area required to sustain the geometrically deformed droplet footprint (from circular to elliptical shape).}\par

\textcolor{black}{In Fig.~\ref{fig:2_1}, we plot $\alpha_R \Pi$ as a function of $r\Pi$, for all fluids ($0\leq \Pi \leq 120$  mN/m) and surfaces ($0\leq r \leq 1.19$) investigated, to examine how the energy-scaled footprint anisotropy evolves with the roughness-weighted capillary energy. We find that an approximately linear relationship,
\begin{equation}
    \alpha_R \Pi = r\Pi + \delta,
\end{equation}
\noindent collapses well all experimental observations, with modest deviation $\delta$ shown in inset.}

\textcolor{black}{At large $r\Pi$ ($r\Pi \gtrsim 100$), corresponding to the weakly wetting limit, the data for every roughness collapse onto the baseline $\alpha_R\Pi = r\Pi$. At intermediate and small values of $r\Pi$, the data depart \emph{above} this baseline, albeit modestly, quantified by $\delta$. Near the strong wetting limit $r\Pi \to 0$, the data again collapse along the baseline. The apparent decrease in $\alpha_R \Pi$ in Fig.~\ref{fig:2_1} reflects the vanishing energy scale $\Pi$ but does not correspond to vanishing anisotropy; instead, $\alpha_R$ itself attains its largest measured values in this limit (see Fig.~\ref{fig:fig_2}f and \ref{fig:fig_2}g). We illustrate the departure of $\alpha_R \Pi$ at large $r$ (shown here for 1.14) with a dotted curve in Fig.~\ref{fig:2_1} corresponding to a descriptive parabolic fit (detailed in SI, see SI Fig. S10 (a) -(b)). }
\textcolor{black}{It reflects an excess spreading energy, $\delta \equiv (\alpha_R - r)\Pi$, which increases with $r$, above the linear baseline, computed directly from the measured $\Pi$ and $\alpha_R$ at each data point (as detailed in SI), and quantifies the deviation from linear scaling. We find $\delta \gtrsim 0$, consistent with roughness-driven elongation.  From the definition of $\delta$, the footprint anisotropy can be expressed as $\alpha_R = r + \delta/\Pi$, decomposed into a geometric term and a combined wetability-geometric term. This expression provides a self-consistency check of the descriptive parameterization of $\delta$. For a planar surface ($r=1$), $\delta \equiv 0$, yielding, $\alpha_R = 1$ corresponding to an circular droplet footprint. For a rough surface ($r>1$), the droplet footprint anisotropy inherits an explicit $\Pi$-dependence through the second term. Since the parabolic-like profile of $\delta(r\Pi)$ vanishes at both the low-and high-$r\Pi$ limits of the experimentally-accessible  window, $ \alpha_R \to r$ in both limits, exhibiting a modest deviation at intermediate $\Pi$. The observation is consistent with Fig. 2g (and SI Fig. S10c) within measurement uncertainty. At a significant surface roughness $r$=1.14, we find a maximum deviation from the linear relation of $\approx$ 20\% at intermediate $r\Pi$.}

\begin{figure*}[ht]
    \centering    \includegraphics[width=0.9\linewidth]{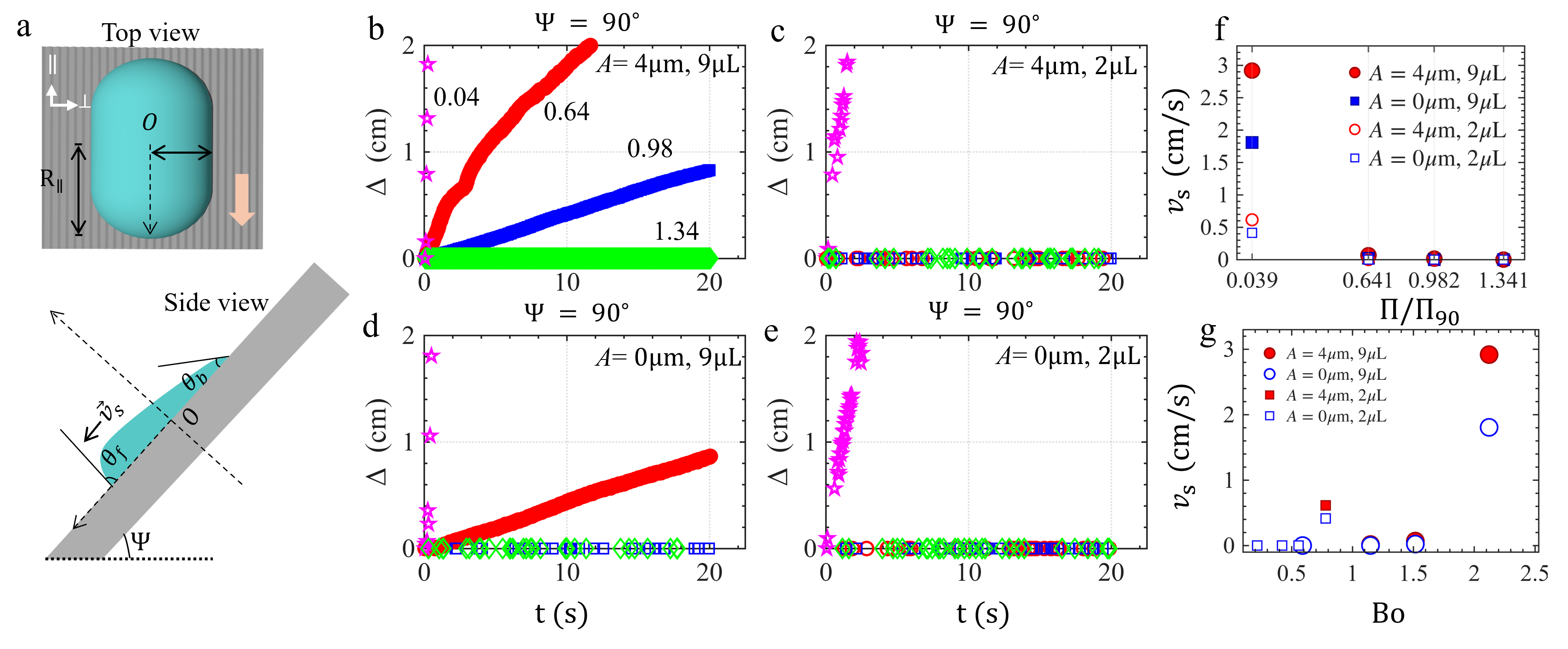}
    \caption{Directional sliding of a 9 $\mu$L droplet of water+silwet-L77 on wrinkled surfaces. (a) Schematic illustrating the top and side views of a droplet on a wrinkled surface, inclined with inclination angle $\Psi$. The droplet footprint radii $R_\parallel$, $R_\perp$, and the direction of sliding relative to the wrinkle direction are all marked. (b,c) The displacement ($\Delta$) of a droplet centroid as a function of time $t$ on a wrinkled surface ($A\approx 4\,\mu$m) at $\Psi = 90^\circ$ for droplet volumes $9\,\mu$L and $2\,\mu$L, respectively. Different symbols correspond to fluids with different capillary energies $\Pi$. (d,e) Corresponding measurements on a planar surface ($A=0\,\mu$m) for droplet volumes $9\,\mu$L and $2\,\mu$L. (f) Sliding velocity $v_s$ as a function of the normalized capillary energy $\Pi/\Pi_{90}$ for wrinkled ($A=4\,\mu$m) and planar ($A=0\,\mu$m) surfaces and different droplet volumes. (g) Sliding velocity $v_s$ plotted against the Bond number $Bo$, illustrating the combined influence of gravitational force and capillary resistance on droplet motion.}
    \label{fig:fig_4}
\end{figure*}
\subsection{Droplet footprint anisotropy phase-map}
To rationalise our observations of different droplet footprint morphology with varying roughness across different surface wettabilities, we next seek to identify distinct wetting regimes in the parameter space $(\Pi(\theta_Y), A)$, that differ in droplet footprint morphology. In particular, we examine the generality of transition in droplet shape anisotropy, $\alpha_R$, with respect to roughness, $r$ and fluid wettability, $\Pi$. Figure~\ref{fig:fig_3}(a) shows the scattered heat-map of droplet shape anisotropy (colour scale indicates the magnitude of $\alpha_R = [0.9, \, 2.3]$) with wrinkle amplitude $A$ (for a fixed wrinkle periodicity, d $\approx\mu$m), $r$ and the wettability parameter $\Pi$. The wrinkling amplitude serves as a quantifier of roughness, $r$, whose variation with for a fixed wrinkle periodicity $d\simeq 32\mu$m is shown in the inset of Fig.~\ref{fig:fig_3}(a). The choice to plot $\alpha_R$ in terms of $A$ rather than the Wenzel roughness $r$ is deliberate: for a microwrinkled surface, $A$ provides a physically intuitive representation of the microwrinkled surface geometry. 
For small wrinkling amplitudes, $A\lesssim 0.2\mu$m, droplets remain nearly isotropic with $\alpha_R \simeq 1.0$ regardless of the magnitude of $\Pi$. In the limit $\Pi \rightarrow 0$, corresponding to a low spreading resistance, increasing $A$ progressively transitions the droplet footprint from circular to anisotropic ($\alpha_R \simeq 1$ to $2.2$). At low $\Pi$, the wrinkling surface amplitude easily deforms the droplet footprint to an elongated shape. In contrast, at a higher value of $\Pi$, the resistance to the droplet spreading becomes sufficiently large that even the larger $A \simeq 4.2 \mu$m fail to deform the footprint and the droplet remains near-circular with $\alpha_R \simeq 1.2$. 
The overlap of experimental data across the diverse set of fluids in the $(\Pi(\theta_Y), A)$-space corroborates that the droplet footprint anisotropy $\alpha_R$ is governed primarily by the interplay between intrinsic wettability ($\Pi$) and wrinkling amplitude ($A$), rather than by fluid-specific physicochemical properties. Based on this observation, we fit all $\alpha_R$ data and partition the $(\Pi(\theta_Y), A)$ parameter space into three practical-relevant wetting `regimes': (i) isotropic, $\alpha_R \lesssim 1.2$, (ii) transition, $1.4 \lesssim \alpha_R \lesssim 1.2$ and (iii) strongly anisotropic regime, $\alpha_R \gtrsim 1.4$. The isotropic regime corresponds to circular droplet footprints, while the strongly anisotropic regime to very elongated droplet footprints. We use a logistic sigmoid function to identify approximate regions that are characterised by near-constant values of $\alpha_R$ in Fig.~\ref{fig:fig_3}(a). The footprint anisotropy $\alpha_R$ is described as:
\begin{equation}
    \alpha_R(\Pi, A) = 1 + \alpha_{R, min} + (\alpha_{R, max} - \alpha_{R, min}) \cdot \sigma\Big(\frac{\Pi - \Pi_c}{W} \Big)
    \label{eq2}
\end{equation}
where, $\sigma$ is the logistic sigmoid function where  $\sigma(x) = 1/(1 - e^{-x})$, $\Pi = 1 - \cos\theta_Y$ and $\Pi_c (A) = c_0 + c_1 A + c_2 A^2$ is the critical wetting parameter, and $W$ is the measure of transition-width. Within this framework, the anisotropy $\alpha_R(\Pi, A)$ is assumed to be a continuous surface on a parameter space $(\Pi(\theta_Y), A)$. The model parameters, $\hat{p}$ in Eq.~\ref{eq2} are: $\hat{p} = \{ c_0, c_1, c_2, \alpha_{R, min}, \alpha_{R, max}, W\}$, obtained by non-linear least square fitting to the experimental data using the Levenberg-Marquardt algorithm, as shown in Fig.~\ref{fig:fig_3}(a). The $\hat{p}$ = [-50.00, 27.02, -2.54, 1.05, 2.23, 20.68] with RMSE = 0.11. Using the fitted parameters $\hat{p}$, we evaluate $\alpha_R(\Pi, A; \hat{p})$ over a dense grid of $(\Pi, A)$ and obtained a continuous parameter space map $(\Pi(\theta_Y), A)$, shown in Fig.~\ref{fig:fig_3}(b). The isolines depicted in  Fig.~\ref{fig:fig_3}(b) correspond to a contour of constant $\alpha_R$ from 1.2 to 1.8. This representation provides an informative phase-map of anisotropic wetting on patterned soft surfaces, identifying wrinkle amplitude $A$ and capillary wetting energy $\Pi$  as the key control parameters dictating the onset and magnitude of droplet footprint anisotropy $\alpha_R$. 
\subsection{Droplet footprint morphology and sliding}
We finally explore the impact of droplet footprint anisotropy on sliding dynamics. We select aqueous Silwet-L77 solutions, which, through its concentration-dependent $\gamma$ spans a wide range of wettability parameter $\Pi$. Specifically, we examine the displacement of a droplet along the direction parallel to surface wrinkles on a microwrinkled surface inclined at an angle, $\Psi$ = 90$^\circ$ relative to the horizontal, across the parameter space $(\Pi(\theta_Y), A)$. 
Experiments were conducted at the extremes of $(\Pi(\theta_Y), A)$, depicted in Fig. 3b, with wrinkle amplitudes of $A \approx 4\,\mu$m, and $0$\,$\mu$m with  wettability parameters, $\tilde{\Pi} = \Pi/\Pi_{90}$ where $\Pi_{90} = \gamma$, yielding $\tilde{\Pi} = [0.04, 0.64, 0.98, 1.34]$. 

On the surface of $A \approx 4\,\mu$m for a $9\,\mu$L droplet, increasing $\tilde{\Pi}$ leads to a slower displacement, $\Delta$, resulting in a reduction in the sliding speed, $v_s = d\Delta/dt$, from 2.9\,cm/s to 0.2\,cm/s and ultimately becoming stationary within the observation time window of 20\,s. 
On the planar surface ($A\approx0$),  $v_s$ decreases with $\tilde{\Pi}$, similar to the previous case, as shown in Fig.~\ref{fig:fig_4}(d). It is apparent from the $\Delta$ vs. $t$ plot that, for the same $\tilde{\Pi}$, the sliding velocity on the microwrinkled surface ($A \approx 4\ \mu$m) consistently exceeds that of the planar surface ($A \approx 0$), i.e., $v_{s,A\approx4}|_{\tilde{\Pi}} > v_{s,A\approx0}|_{\tilde{\Pi}}$, demonstrating that surface wrinkling promotes faster droplet sliding. For smaller droplet volumes (2$\mu$L), sliding is observed at $\tilde{\Pi} = 0.04$, while for all other tested values of $\tilde{\Pi}$, the droplet remains stationary as shown in Fig.~\ref{fig:fig_4}(c) and (e). The observation of a greater sliding speed on the wrinkled surface is thus reproduced with the smaller volume of $2\mu$L, with $v_{s,A\approx4}|_{\tilde{\Pi} = 0.04} = 0.6$\,cm/s and $v_{s,A\approx0}|_{\tilde{\Pi} = 0.04}=0.4$\,cm/s, respectively, confirming that $v_{s,A\approx4}|_{\tilde{\Pi}} > v_{s,A\approx0}|_{\tilde{\Pi}}$. The variation in sliding speed for different volumes and wettability parameter $\tilde{\Pi}$ for both $A= 4$ and 0 $\mu$m surfaces is summarised in Fig.~\ref{fig:fig_4}(f). \par
To elucidate the sliding dynamics in the wrinkled ($A\approx4\mu$m) and planar ($A\approx0\mu$m) surfaces across different values of $\tilde{\Pi}$, displayed in Fig.~\ref{fig:fig_4}(b)-(e), we further scrutinise our observation by examining the sliding speed as a function of Bond number $Bo$ for different volumes as shown in Fig.~\ref{fig:fig_4}(g). For $Bo \simeq 0.8$, we observe a non-zero sliding speed ($v_s \neq 0$), whose magnitude increases on increasing $Bo$, irrespective of surface type and droplet volume. This indicates that beyond this $Bo$, the gravitational force is comparable or greater than the capillary retention force, leading to the sliding motion of a droplet. The difference in magnitude of $v_s$ on different surfaces with $v_{s,A\approx4}|_{\tilde{\Pi}} > v_{s,A\approx0}|_{\tilde{\Pi}}$ can be rationalised by invoking differences in the droplet footprint morphology on wrinkled and planar surfaces. The droplets on the wrinkled surface are elongated, and on the planar surface are circular, with $R_\perp$ being larger for the elongated footprint than the circular one. As the sliding speed, $v_s \propto 1/R_\perp$~\cite{lama2025iso}, a smaller $R_\perp$ for a droplet on a wrinkled surface compared to that of a planar surface intuitively motivates the greater sliding speeds observed on wrinkled surfaces. 
\section{Conclusion}
We systematically investigated how uniaxial (1D) microwrinkle roughness and capillary wetting energy influence droplet footprints across a diverse range of fluids, with surface tensions $\gamma$ spanning 22-73 mN/m and intrinsic contact angle $\theta_Y$ spanning 0--120$^\circ$, and thereby impact their sliding motion on inclined substrates. We experimentally determine droplet footprint anisotropy $\alpha_R$ and estimate the effective capillary energy density for wrinkled surface, as $r\Pi = r(1 - \cos {\theta_Y})$, quantifying the energy barrier resisting the contact line motion. \textcolor{black}{We find that a linear scaling between $\alpha_R\Pi \approx r\Pi$, approximately collapses all experimental data for distinct $\gamma$ and $\theta_Y$, and surfaces of distinct roughness $r$. A modest deviation $\delta$ increases, as expected with roughness $r$ and decreases with $\gamma$ or $\theta_Y$, yet remains small ($\sim$10\%) for practically relevant $r$ ($\sim$1.14) and representative fluids. We construct a map of droplet footprint anisotropy $\alpha_R$ as a function of capillary energy density $\Pi$ and wrinkling amplitude $A$ (at constant periodicity 32$\pm$4 $\mu$m).} Based on the magnitude of the anisotropy, distinct sliding behaviours follow for droplets on  wrinkled surfaces. Under conditions of droplet sliding, unidirectional surface wrinkles enhance their sliding speed along the wrinkle ridge orientation. Overall, these findings provide a framework describing the anisotropic wetting in terms of roughness and capillary energy density, relevant to numerous practical applications, from the spreading of agrichemicals to the design of self-cleaning surfaces. 

\section*{Declarations}

\noindent{\bf Acknowledgements} We acknowledge funding from the European Union (HORIZON-CL4-2021-RESILIENCE-01-20) underwritten by UKRI (InnovateUK 10042469) for the Triple-A-COAT consortium. JTC thanks the EPSRC (EP/V056891/1) and the Royal Academy of Engineering (RCSRF1920/10/60) for funding a Research Chair. We acknowledge De Sangosse Ltd, U.K., for providing us with Silwet-L77 for our research. 
\vspace{0.3cm}

\noindent{\bf Conflicts of Interests} The authors do not have conflicts of interests.
\vspace{0.3cm}

\noindent{\bf Author Contributions} HL and JTC designed the study. Data collection was performed by HL and LMGT. Data analysis and modelling was performed by HL with contributions from JTC. The manuscript was drafted by HL with contributions from JTC and LMGT. All authors read and approved the final manuscript.

\vspace{0.3cm}
\noindent{\bf Data Availability} Data will be made available on request from the authors.

\bibliography{ref}

\end{document}



\title{Supplementary Information \\ ``Anisotropic wetting on uniaxial wrinkled surfaces: drop deformation scaling with roughness and intrinsic fluid wettability''}

\author{Hisay Lama}
\affiliation{Department of Chemical Engineering, Imperial College London, London SW7 2AZ, United Kingdom}%

\author{Luis M. G. Torquato}
\affiliation{Department of Chemical Engineering, Imperial College London, London SW7 2AZ, United Kingdom}%

\author{Jo\~ao T. Cabral}
\affiliation{Department of Chemical Engineering, Imperial College London, London SW7 2AZ, United Kingdom}%
\date{\today}
\maketitle

\section{Estimation of periodicty and amplitude of microwrinkles } \label{sec:wrinkle}
We estimate the microwrinkle amplitude and the periodicity across the multiple regions from the surface profile images. Due to the large droplet size (radii varying from 3 to 7 \,mm) compared to the size of the microwrinkles characteristic ($A, d$), we estimate the amplitude and periodicity of the microwrinkles by spatially averaging over multiple locations in the sample. The mean magnitude of $A$ and $d$ is used to estimate the Wenzel roughness, $r$. 
\newpage

\section{Reference liquids and surfactant solutions with wide varying wettability}
\label{sec:surfactant_solution}
Surface tension of the simple fluids was obtained from the manufacturer's specification, chemical databases and published literature. The respective source of surface-tension for simple fluids include -  (i) silicone oil~\cite{silicone_oil}, (ii) hexadecane~\cite{rolo2002surface}, (iii) triethylene glycol divinyl ether~\cite{teg}, (iv) mineral oil~\cite{mineral_oil}, (v) soyabean oil~\cite{bhatluri2015separation}, (vi) olive oil~\cite{xu2017effects}, (vii) polyethylene glycol~\cite{wu2011effect}, (viii) glycerol~\cite{glycerrol} and (ix) milli-Q water (measured through pendant drop tensiometry). All fluids, except Soybean oil and olive oil, are purchased from Sigma Aldrich, USA, while the remaining are obtained from the local supermarket.   

Silwet L-77 was acquired from De Sangosse Ltd and is an industrial surfactant formulation comprising methyl-capped polyalkyleneoxide modified heptamethyltrisiloxane and 3-(polyoxyethylene) propylheptamethyltrisiloxane as the active ingredients at an 84\% w/w total concentration. This formulation has been shown to exhibit `superspreading' in aqueous solution~\cite{ivanova2010critical}. In dynamic contact angle studies that show a decrease in contact angle with time, this behaviour was attributed to the hydrolysis of the Si-O bonds in the trisiloxane headgroup through~\cite{radulovic2010ageing}. This spreading behaviour that can be tuned by varying the concentration below the critical micelle concentration (cmc)~\cite{tang2008comparison}, and hence access to a range of contact angles, coupled to the approximately constant viscosity over these concentration ranges ($\simeq$ 0.89 mPa s), makes this an ideal complex fluid of constant chemistry for this study. The surface tension of aqueous solutions of Silwett L-77 and CTAB was measured using pendant drop tensiometry (DSA25S, Krüss, Germany). For consistency, we recorded the surface tension after 100 seconds of liquid-air interface formation, and noted its steady value (see Fig.\,S1). At the cmc, the surface tension of CTAB and Silwett L77 solutions are 35 mN/m and 22 mN/m respectively (see Fig.\,S2). Note that silwett-L77 hydrolyses over a long duration; our measurements are within the timescale ($<$ 100 s) where chemical intricacies driven by surfactant hydrolysis are not relevant.


\newpage

\section*{Supplementary Figures}
\begin{figure}[htb]
    \centering
    \includegraphics[width=0.7\textwidth]{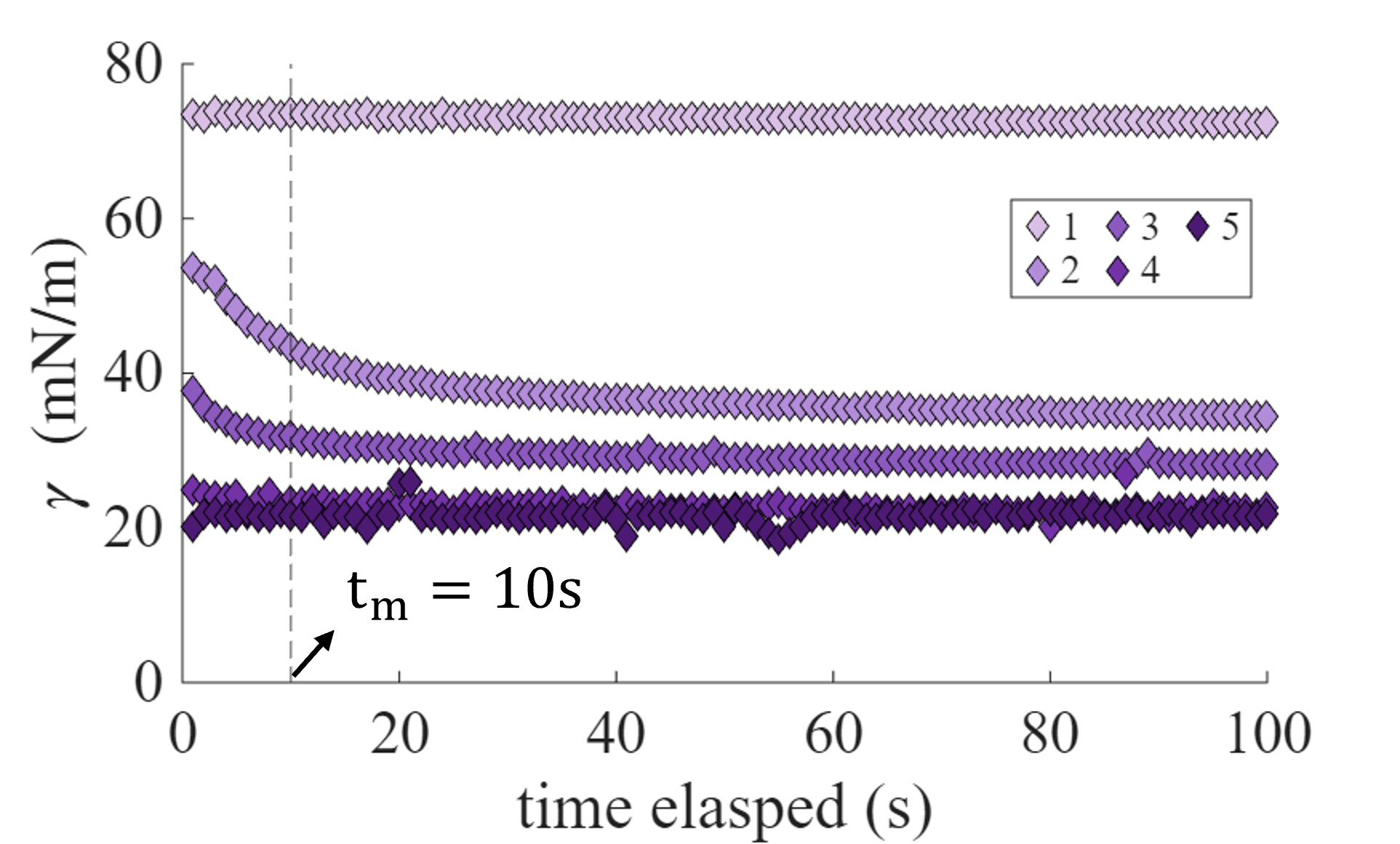}
    \caption{Liquid--air surface tension, $\gamma$, of aqueous Silwet L-77 solutions at different volume fractions in water (0, 0.002, 0.003, 0.013, and 0.070 v/v\%) labelled as 1, 2,3, 4 and 5 respectively, are measured as a function of time using pendant-drop tensiometry. The time $t_m$ denotes the measurement time at which the surface tension reaches a steady value. }
    \label{fig:SIfigure1}
\end{figure}
\begin{figure}[htb]
    \centering
    \includegraphics[width=0.8\textwidth]{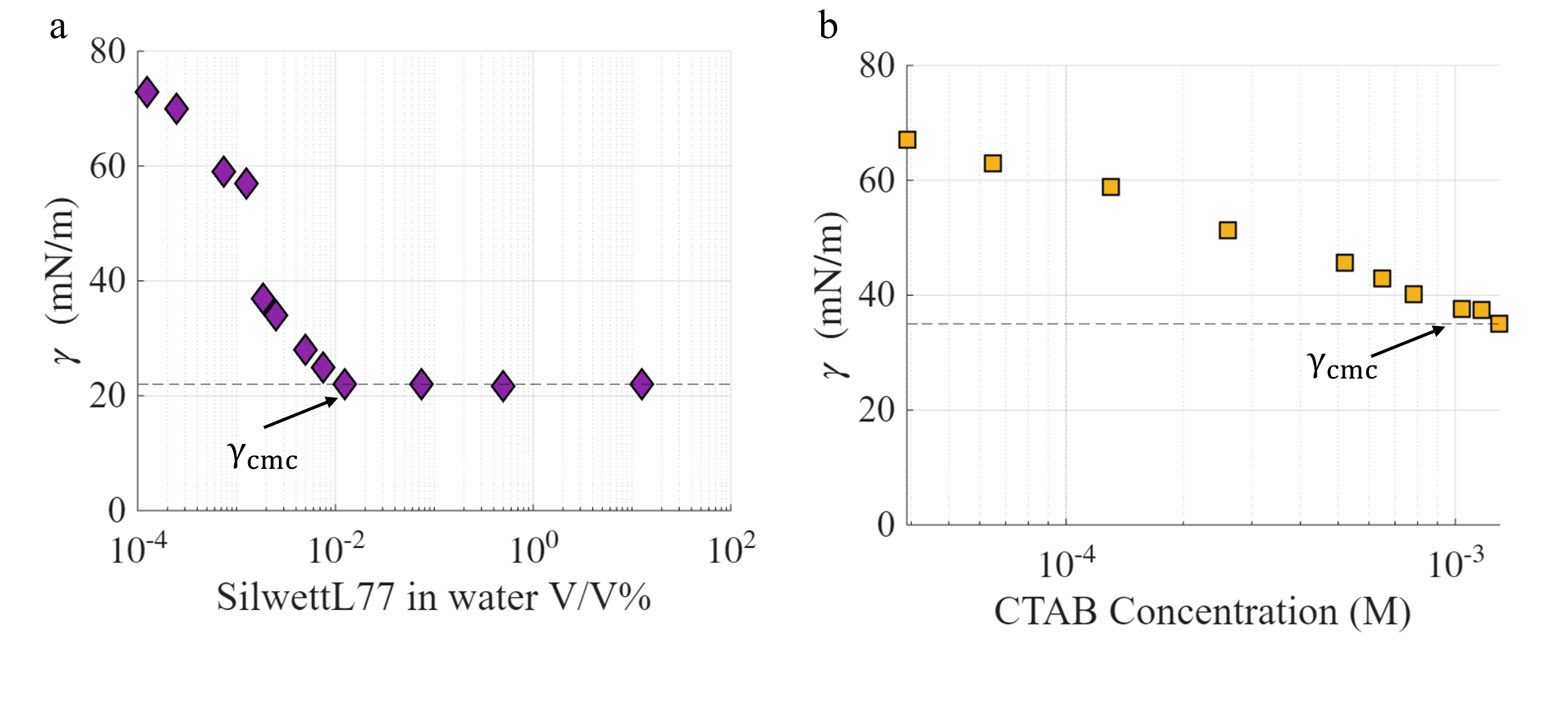}
    \caption{Liquid–air surface tension, $\gamma$, for (a) aqueous Silwet L-77 solutions at different volume fractions of the stock solution in Milli-Q water, and (b) aqueous CTAB solutions at different molar concentrations in Milli-Q water. The surface tension at the critical micelle concentration (CMC) is indicated as $\gamma_{\mathrm{cmc}}$. The CMC surface tension is approximately 22 mN\,m$^{-1}$ for Silwet L-77 and 35 mN\,m$^{-1}$ for CTAB.}
    \label{fig:SIfigure2}
\end{figure}
\begin{figure}[h]
    \centering
    \includegraphics[width=0.8\textwidth]{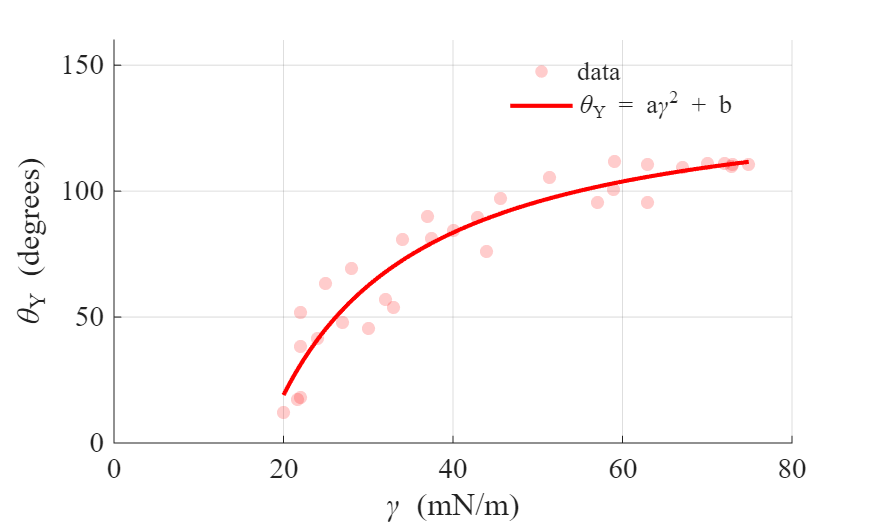}
    \caption{Representative plot of the equilibrium contact angle, $\theta_Y$, as a function of surface tension, $\gamma$, for aqueous Silwet L-77 solutions on PDMS surfaces. The scattered points correspond to experimental measurements, while the solid curve represents a second-degree polynomial fit used as a calibration curve.}
    \label{fig:SIFigure3}
\end{figure}
\begin{figure}[h]
    \centering
    \includegraphics[width=0.7\hsize]{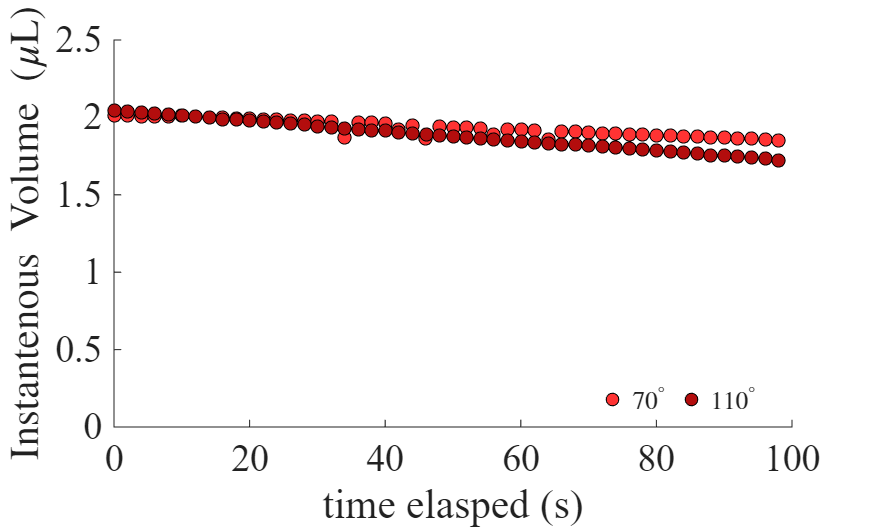}
    \caption{Instantaneous droplet volume as a function of elapsed time for a 2\,$\mu$ L sessile drop on planar PDMS surfaces with $\theta_Y = 70^\circ$ and $\theta_Y = 90^\circ$. Over a period of 100\,s, the volume decrease due to evaporation is approximately 0.2\,$\mu$L.} 
    \label{fig:SIFigure4}
\end{figure}

\begin{figure}[h]
    \centering
    \includegraphics[width=0.8\hsize]{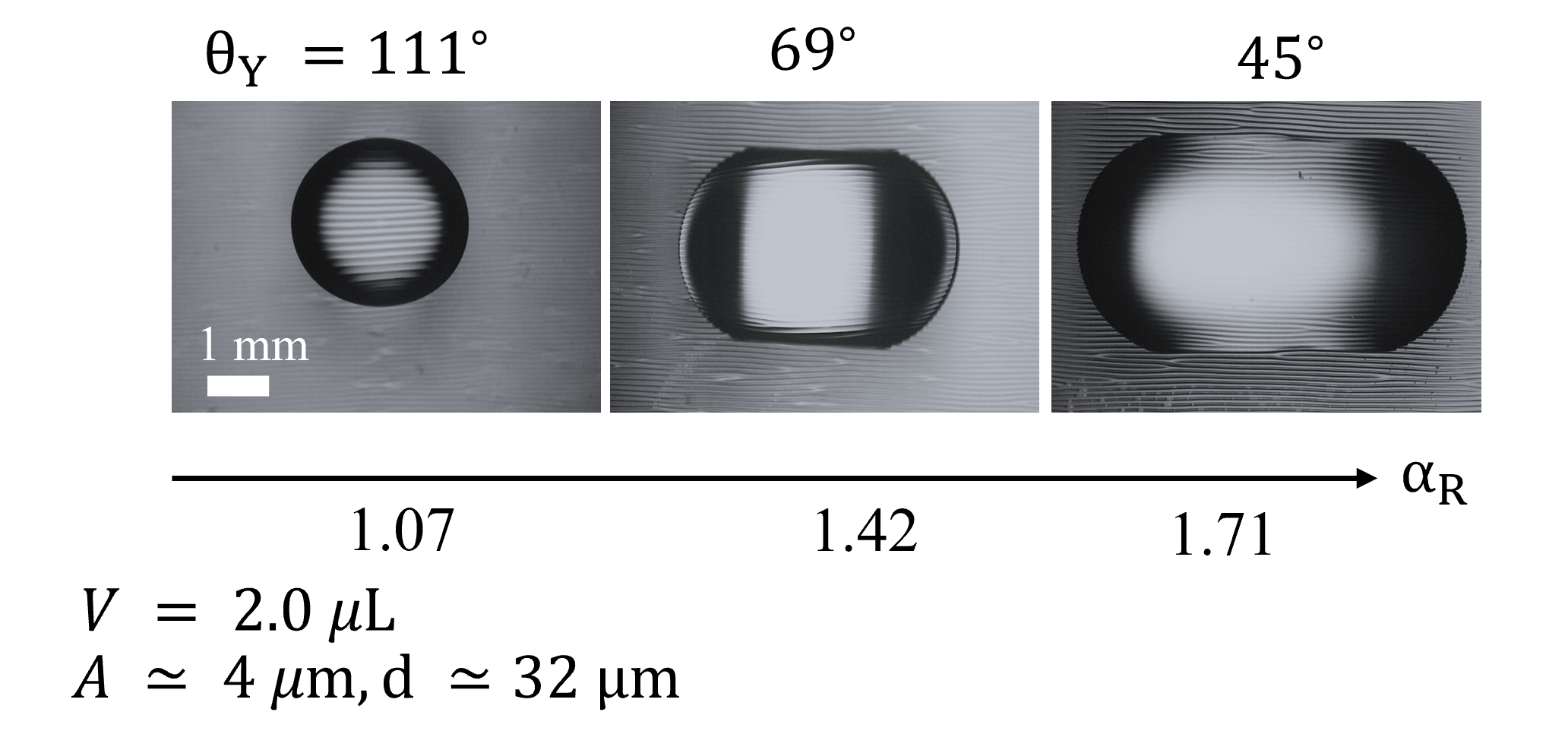}
    \caption{Microscopy images of sessile droplets (volume = 2\,$\mu$ L) on wrinkled surfaces with amplitude $A \simeq 4\,\mu$m and wavelength $d \simeq 32\,\mu$m for intrinsic contact angles $\theta_Y = 111^\circ$, $69^\circ$, and $45^\circ$. From left to right, the droplet footprint transitions from nearly circular to an elongated capsule-like shape with decreasing $\theta_Y$.}
    \label{fig:SIFigure5}
\end{figure}
%

\begin{figure}[h]
    \centering
    \includegraphics[width=0.7\hsize]{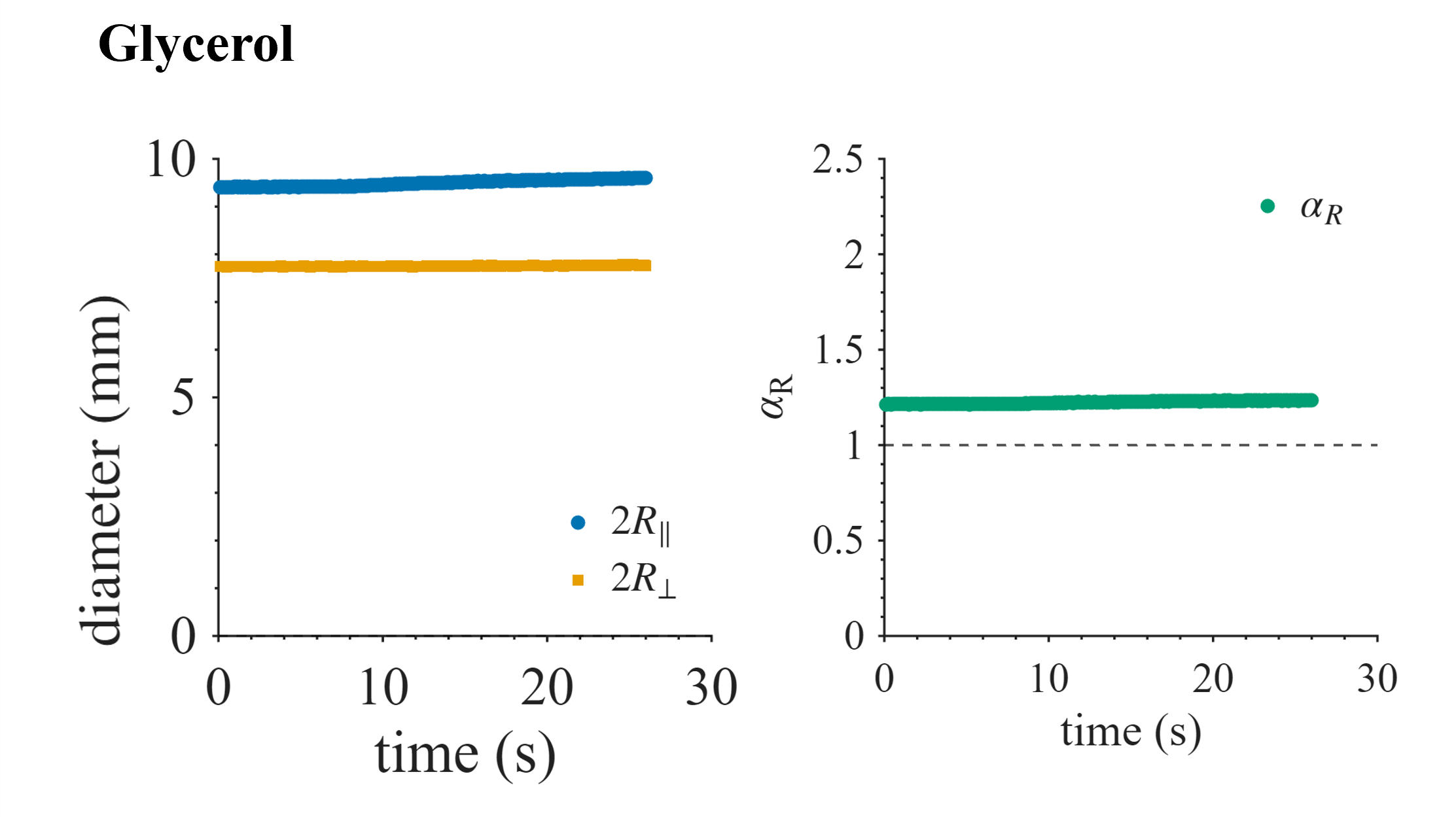}
    \caption{(Left) Instantaneous footprint diameters of a glycerol droplet ($\gamma \simeq 63$mN/m) measured perpendicular ($\perp$) and parallel ($\parallel$) to the wrinkle ridges, denoted as $R_\perp$ and $R_\parallel$, respectively, as a function of time during spreading. (Right) Droplet footprint anisotropy, $\alpha_R = R_\parallel / R_\perp$, as a function of time during the initial spreading stage.}
    \label{fig:SIFigure6}
\end{figure}
%
\begin{figure}[h]
    \centering
    \includegraphics[width=0.7\hsize]{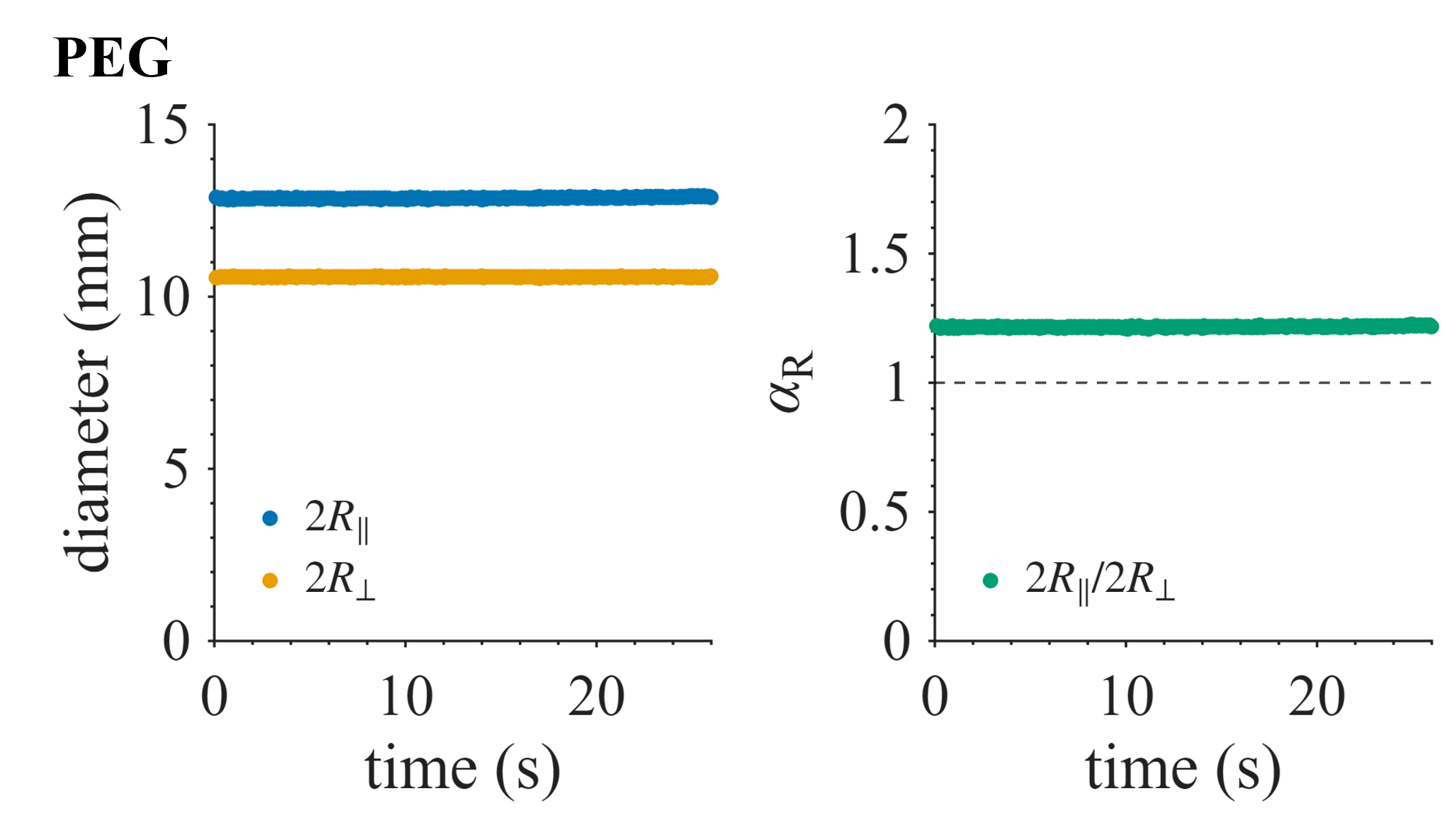}
    \caption{(Left) Instantaneous footprint diameters of a polyethylene glycol droplet ($\gamma \simeq 43$mN/m) measured perpendicular ($\perp$) and parallel ($\parallel$) to the wrinkle ridges, denoted as $R_\perp$ and $R_\parallel$, respectively, as a function of time during spreading. (Right) Droplet footprint anisotropy, $\alpha_R = R_\parallel/R_\perp$, plotted as a function of time during the initial spreading stage. }
    \label{fig:apparent_ca}
\end{figure}
\begin{figure}[h]
    \centering
    \includegraphics[width=0.7\hsize]{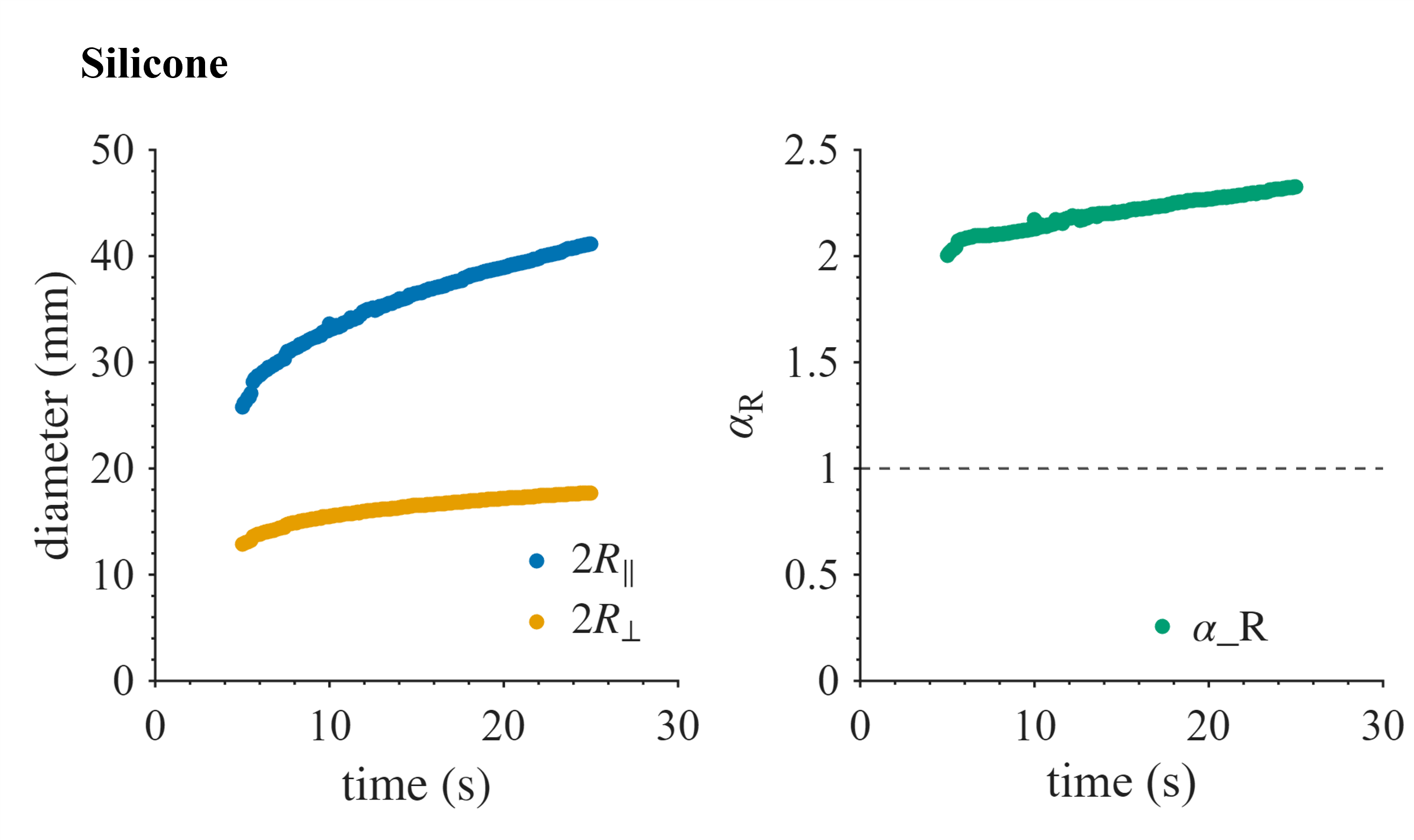}
    \caption{(Left) Instantaneous footprint diameters of a silicone oil droplet ($\gamma \simeq 20$mN/m) measured perpendicular ($\perp$) and parallel ($\parallel$) to the wrinkle ridges, denoted as $R_\perp$ and $R_\parallel$, respectively, as a function of time during spreading. (Right) Droplet footprint anisotropy, $\alpha_R = R_\parallel/R_\perp$, plotted as a function of time during the initial spreading stage.}
    \label{fig:apparent_ca}
\end{figure}
\begin{figure}[h]
    \centering
    \includegraphics[width=0.8\hsize]{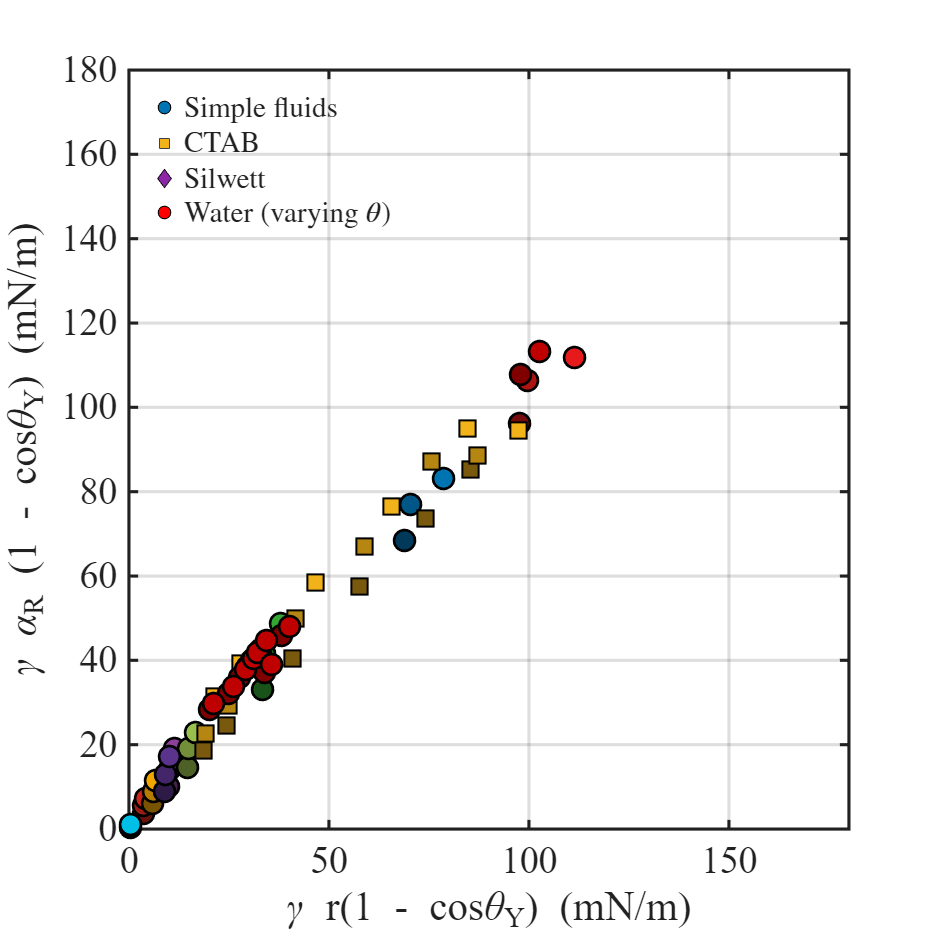}
    \caption{Droplet anisotropy–weighted capillary energy, $\alpha_R \Pi$, plotted as a function of the roughness-enhanced capillary energy, $r\Pi$. Data obtained for droplets on surfaces with different surface free energies (resulting in different $\theta$) collapse onto a common trend and overlap with the corresponding measurements for water. The collapse of all scattered data confirms the generality of the scaling across fluids with diverse surface tensions.}
    \label{fig:apparent_ca}
\end{figure}

\begin{figure}[h]
    \centering
    \includegraphics[width=\hsize]{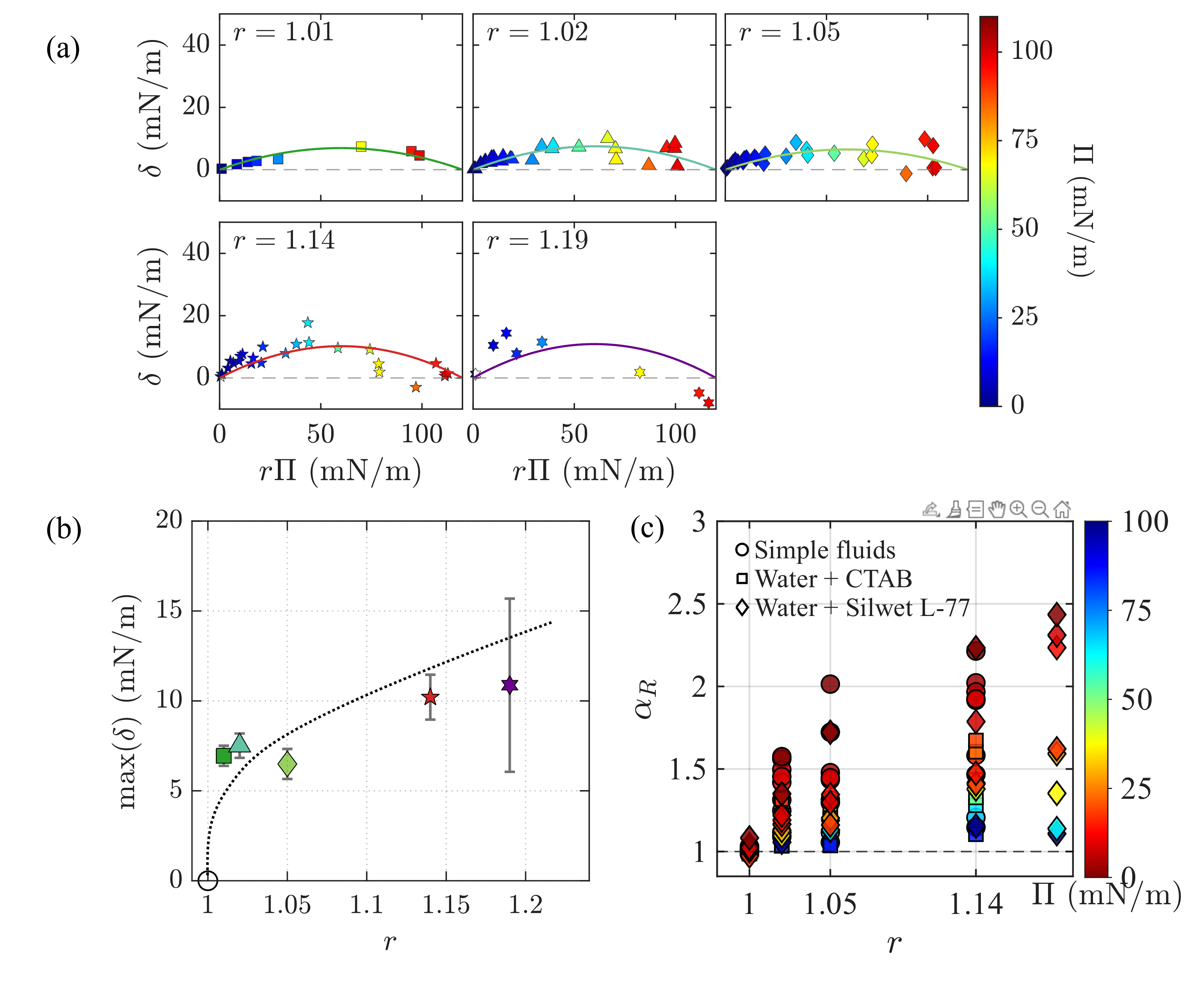}
   \caption{Excess droplet deformation energy vs.\ $r\Pi$ across roughness levels. (a) $\delta=(\alpha_R-1)\Pi$ vs.\ $r\Pi$ for $r=1.01$--$1.19$, colored by $\Pi=\gamma(1-\cos\theta_Y)$. The dashed line show the $\alpha_R \Pi = r\Pi$ baseline ($\delta\equiv0$); curves are fits to $\delta=A(r\Pi)[L-(r\Pi)]$. The data scatter observed for $r$ = 1.19 is attributed to dynamic surface tension variations in surfactant solution samples (while remaining $r$ include predominantly simple fluids). (b) The peak of the fitted curve, $\max(\delta)=AL^2/4$ vs.\ $r$, with SE error bars from the $(A,L)$ covariance. The open circle marks the $r=1$ baseline. The dotted line  passing is a guide to an eye. (c) $\alpha_R$ vs. $r$ for three fluid systems, colored by $\Pi = \gamma(1 - \cos\theta_Y)$. Dashed line: $\alpha_R = 1$ (isotropic baseline). } 
 \label{fig:apparent_delta}
\end{figure}
\newpage
The Fig. S10a, shows $\delta(r,\Pi)$ as a function of $r\Pi$, with a second-order polynomial fit to the data overlaid to guide the eye. It is a fitted to an expression $\delta=A(r\Pi)[L-(r\Pi)]$ with a peak value, $\max(\delta)=AL^2/4$. The peak height of $\delta$, estimated at $r\Pi \approx 60$mN/m, increases monotonically with increasing roughness $r$, indicating that rougher surfaces store progressively more excess energy in contact-line deformation at any given capillary-energy scale.
\clearpage
\newpage
\bibliography{ref}%